\documentclass[aps,prb,reprint,superscriptaddress]{revtex4-2}
\usepackage{amsmath,amssymb}
\usepackage{graphicx}
\usepackage[colorlinks,linkcolor=blue,anchorcolor=blue,citecolor=blue,urlcolor=blue]{hyperref}
\usepackage{booktabs}
\usepackage{multirow}
\usepackage[textsize=tiny,backgroundcolor=yellow]{todonotes}

\begin{document}


\title{Stochastic path integral study of electron-phonon coupling and superconductivity in Mg$_2$RhH$_6$}



\author{Yucheng Ding}
\affiliation{International Center for Quantum Materials, Peking University, Beijing 100871, China}
\author{Junren Shi}
\email{junrenshi@pku.edu.cn}
\affiliation{International Center for Quantum Materials, Peking University, Beijing 100871, China}
\affiliation{Collaborative Innovation Center of Quantum Matter, Beijing 100871, China}


\date{\today}

\begin{abstract}
	Mg$_2$RhH$_6$ is the first experimentally synthesized compound among the SM$_2$-TM-H$_6$ family, which have been predicted to be high-temperature hydride superconductors under ambient pressure. However, experimental results of Mg$_2$RhH$_6$ differ substantially from theoretical predictions in terms of its ambient-pressure instability and suppressed superconducting transition temperatures ($T_c$). Given that these discrepancies often arise from the quantum and anharmonic effects of hydrogen ions, we adopt the stochastic path-integral approach to investigate the electron-phonon coupling and superconductivity in Mg$_2$RhH$_6$ from 0 to 50~GPa. We obtain reduced $T_c$ of 35--42~K, closer to experimental values, and a decreasing $T_c$-pressure relationship from 0 to 50~GPa. The reduced $T_c$ predictions mainly originate from the suppressed electronic density of states at the Fermi level caused by the ionic fluctuations that broaden the density-of-states peak, while the phonon anharmonicity is relatively weak. Yet, our path integral molecular dynamics simulations in the canonical ensemble show no signs of instability and decomposition in Mg$_2$RhH$_6$ at ambient pressure observed in experiments.
\end{abstract}


\maketitle

\section{Introduction}
Hydrides are ideal candidates for achieving high-temperature conventional superconductivity~\cite{hydride_Ashcroft}. According to the celebrated Bardeen-Cooper-Schrieffer (BCS) theory, the light hydrogen atoms provide both high phonon frequency and strong electron-phonon coupling (EPC), favoring high superconducting transition temperatures ($T_c$). Over the past decade, various high-$T_c$ hydride superconductors have been theoretically predicted and experimentally synthesized under high pressure~\cite{hydride_review}, such as H$_3$S~\cite{H3S_exp}, LaH$_{10}$~\cite{LaH10_exp1,LaH10_exp2}, CaH$_6$~\cite{CaH6_exp1,CaH6_exp2}, YH$_6$ and YH$_9$~\cite{YH6_exp1,YH_exp2,YH_exp3}, all exhibiting $T_c$ exceeding 200~K, with recent progress in LaSc$_2$H$_{24}$~\cite{LaSc2H24} even approaching room-temperature superconductivity. However, extreme pressure limits the practical application of these materials. In the past few years, attention has shifted to high-$T_c$ hydride superconductors under ambient pressure. Various ambient-pressure hydride superconductors with diverse crystal structures have been theoretically predicted~\cite{X2MH6_1,X2MH6_2,ambient_search,ambient_search_2}, including the SM$_2$-TM-H$_6$ family, with maximum predicted $T_c$ of 160~K~\cite{Mg2IrH6}.

Despite the abundance of theoretical predictions, the experimental verification of ambient-pressure hydride superconductors remains scarce. This is because all ambient-pressure hydride superconductors with high $T_c$ values are metastable~\cite{ambient_search,ambient_search_2,ambient_maximum,ambient_thermodynamic}, which means they are not thermodynamically stable and are only considered dynamically and kinetically stable. This poses great challenges to the design of reaction pathways and conditions in experimental synthesis. It is not until recently that Mg$_2$RhH$_6$, one of the previously predicted ambient-pressure hydride superconductors with the lowest energy above the convex hull~\cite{ambient_search,ambient_search_2}, has been experimentally synthesized, albeit not at ambient pressure~\cite{Mg2RhH6}.

However, substantial discrepancies arise between the experimental results of Mg$_2$RhH$_6$ and earlier theoretical predictions. Mg$_2$RhH$_6$ is only stable above 30~GPa in experiments and decomposes into Mg$_2$RhH$_5$ upon decompression below 30~GPa~\cite{Mg2RhH6}, in contrast to prior belief that it is metastable at ambient pressure~\cite{X2MH6_1,X2MH6_2,ambient_search}. Its experimental $T_c$ being 24--29~K at 30--53~GPa~\cite{Mg2RhH6} is also much lower than theoretical predicted values of 45--62~K at 0--50~GPa~\cite{Mg2RhH6,X2MH6_1,X2MH6_2,ambient_search}. The instability of ambient-pressure hydride superconductors and the overestimation of $T_c$ in theoretical calculations are often attributed to the quantum and anharmonic effects of hydrogen ions~\cite{H3S_SSCHA,CaH6_SSCHA,YH_SPIA,Li2AuH6_SPIA}.

In this paper, we investigate the EPC and superconductivity of Mg$_2$RhH$_6$ from 0 to 50~GPa and its stability at ambient pressure, incorporating both quantum and thermal fluctuations of hydrogen ions. To achieve this, we adopt the stochastic path-integral approach (SPIA)~\cite{SPIA,H_SPIA,H3S_SPIA}, a nonperturbative method for determining the $T_c$ of conventional superconductors based on path integral molecular dynamics (PIMD)~\cite{PIMD,AI_PIMD}, which makes no assumptions about the nature of ion motion. We obtain reduced $T_c$ of 35--42~K, closer to experimental values, and a decreasing $T_c$-pressure relationship from 0 to 50~GPa. The reduced $T_c$ predictions mainly originate from the suppressed electronic density of states (DOS) at the Fermi level caused by the ionic fluctuations that broaden the DOS peak, while the phonon anharmonicity is weak and makes little contribution. Our PIMD simulations in the canonical ensemble reveal no signs of instability and decomposition in Mg$_2$RhH$_6$ at ambient pressure observed in experiments.

The remainder of the paper is organized as follows. In Sec.~\ref{sec:SPIA}, we give a brief introduction of SPIA. In Sec.~\ref{sec:SC}, we apply SPIA to study the EPC and superconductivity in Mg$_2$RhH$_6$. The computational details are provided in Sec.~\ref{sec:computation}. We then present the results of our PIMD and SPIA calculations in Sec.~\ref{sec:PIMD} and Sec.~\ref{sec:results}, respectively, and compare them with prior studies in Sec.~\ref{sec:comparison}. Finally, we summarize our results in Sec.~\ref{sec:summary}.

\section{Stochastic path-integral approach\label{sec:SPIA}}
SPIA starts from PIMD to simulate the ion motion, and determines the effective interaction between electrons through the fluctuation of the electron-ion scattering $T$ matrix in PIMD simulations. Specifically, we calculate $\Gamma_{11^\prime}=-\beta\langle\mathcal{T}_{11^\prime}[\boldsymbol{R}(\tau)]\mathcal{T}_{\bar{1}\bar{1}^\prime}[\boldsymbol{R}(\tau)]\rangle_C$, where $\hat{\mathcal{T}}[\boldsymbol{R}(\tau)]$ is the electron-ion scattering $T$ matrix with respect to the imaginary time-dependent ion configuration $\boldsymbol{R}(\tau)$, and $\langle\cdots\rangle_C$ denotes the average over PIMD sampling configurations. $\Gamma_{11^\prime}$ describes the scattering amplitude of a time-reversal electron pair from $(1,\bar{1})$ to $(1^\prime,\bar{1}^\prime)$. The effective electron-electron interaction $\hat{W}$ induced by ion motion is determined by solving the Bethe-Salpeter equation
\begin{equation}
	W_{11^\prime}=\Gamma_{11^\prime}+\frac{1}{\hbar^2\beta}\sum_2W_{12}|\bar{\mathcal{G}}_2|^2\Gamma_{21^\prime},
\end{equation}
where $1=(n,\boldsymbol{k},\omega_j)$ is the state index for the generalized Bloch states that diagonalize the electron Green's function $\hat{\bar{\mathcal{G}}}$~\cite{H3S_SPIA}, with $n$ and $\boldsymbol{k}$ being band and quasi-wave vector indices, and $\omega_j$ being the Fermionic Matsubara frequency.

It is rigorously shown in Ref.~\cite{SPIA} that the effective electron-electron interaction determined above enters the linearized Eliashberg equation~\cite{Allen-Dynes} in the same manner as conventional theories for determining $T_c$. For Mg$_2$RhH$_6$, we apply the isotropic approximation~\cite{X2MH6_1,ambient_search} and calculate the EPC parameters $\lambda(j-j^\prime)$ by averaging the effective interaction $\hat{W}$ over the Fermi surface, i.e.,
\begin{equation}
	\lambda(j-j^\prime)=-N(\epsilon_F)\langle W_{11^{\prime}}\rangle_{\mathrm{FS}},
	\label{eq:lambda}
\end{equation}
where $j-j^\prime$ gives a bosonic Matsubara frequency $\nu_{j-j^\prime}=\omega_j-\omega_{j^\prime}$, $N(\epsilon_F)$ is the electron DOS at the Fermi level, and $\langle\cdots\rangle_{\mathrm{FS}}$ denotes the average for all initial states $(n\boldsymbol{k})$ and final states $(n^\prime\boldsymbol{k}^\prime)$ over the Fermi surface.

According to the pairing instability condition in Ref.~\cite{SPIA}, the $N(\epsilon_F)$ in Eq.~\eqref{eq:lambda} is defined by the summation of the imaginary part of the electron Green's function $\hat{\bar{\mathcal{G}}}$ on a dense $\boldsymbol{k}$ grid. This can be approximated by the average of the DOS, calculated here with Lorentzian smearing, over random PIMD sampling configurations and supercell twisted boundary conditions~\cite{LMH_SPIA}, which facilitates rapid convergence (see Appendix~\ref{sec:convergence}). The half-width $\gamma$ of the Lorentzian is given by the renormalized Matsubara frequency $\tilde{\omega}(0)=\frac{\pi}{\hbar\beta}(1+\lambda(0))$~\cite{SPIA}. Meanwhile, the average of the effective interaction $\hat{W}$ is performed within a hard cutoff near the Fermi surface to mitigate the limited state sampling arising from the finite supercell size. The half-width of the hard cutoff is set to the characteristic maximum phonon frequency $\omega_{\mathrm{ph}}$.

\section{Electron-phonon coupling and superconductivity\label{sec:SC}}

\subsection{Computational details\label{sec:computation}}
The crystal structures of Mg$_2$RhH$_6$ of $Fm\bar{3}m$ space group at 0~GPa, 30~GPa, and 50~GPa are taken from Ref.~\cite{Mg2RhH6} and structurally optimized, with lattice parameters of the primitive cell being 4.67~\AA, 4.31~\AA, and 4.18~\AA, respectively. All PIMD and density functional theory (DFT) calculations are performed using a modified version of the Vienna \textit{ab initio} simulation package (VASP) code~\cite{VASP,H_SPIA}. The projector-augmented wave (PAW) method~\cite{PAW} is used to describe the ion-electron interaction, and the Perdew-Burke-Ernzerhof (PBE) functional~\cite{PBE} is used to describe the exchange-correlation effect of electrons.

To accelerate the PIMD simulation while maintaining its first-principles accuracy, we apply the machine learning force field (MLFF) module of VASP~\cite{MLFF_1,MLFF_2,MLFF_3}. The modified program allows an on-the-fly training of MLFF in (PI)MD simulations~\cite{LMH_SPIA}. The details of training can be found in Appendix~\ref{sec:MLFF}.

Using the MLFFs generated above, we perform PIMD simulations for Mg$_2$RhH$_6$ in a $3\times3\times3$ supercell containing 243 atoms at 0~GPa, 30~GPa, and 50~GPa, respectively. The imaginary-time path integral is discretized with bead number $N_b=24$. All simulations are performed in the canonical (NVT) ensemble at 50~K with a Langevin thermostat~\cite{Langevin} to control the temperature, where the Langevin friction coefficient is set to 10~ps$^{-1}$ for all atomic centroid modes. The overall simulation time is 3~ps with a time step of 0.5~fs.

For SPIA calculations, the ion configurations of Mg$_2$RhH$_6$ are uniformly sampled with a spacing of 40 time steps after a 0.5-ps equilibration. DFT calculations are performed for these configurations. An energy cutoff of 250~eV for plane waves is used to expand electron wave functions, and a $2\times2\times2$ $\Gamma$-centered $\boldsymbol{k}$-point grid is used to sample the Brillouin zone of the supercell. The converged DFT results are then used as inputs of our MATLAB implementation of SPIA~\cite{SPIA_program}. Finally, the effective electron-electron interaction $\hat{W}$ is calculated on a $3\times3\times3$ $\boldsymbol{k}$-point grid of the supercell. When evaluating the EPC parameters in Eq.~\eqref{eq:lambda}, the half-width $\gamma$ of the Lorentzian smearing is $\tilde{\omega}(0)\approx0.02$~eV, and the half-width of the hard cutoff is set to 0.25~eV, comparable to the characteristic $\omega_{\mathrm{ph}}$ of Mg$_2$RhH$_6$~\cite{X2MH6_1,ambient_search}. The Morel-Anderson pseudopotential~\cite{mustar} is set to $\mu^*=0.16$ as renormalized from the Fermi-surface averaged Coulomb interaction $\mu=0.45$ for Mg$_2$RhH$_6$~\cite{ambient_search}. The convergence of calculation is tested in Appendix~\ref{sec:convergence}.

\subsection{PIMD simulations\label{sec:PIMD}}
\begin{figure}[htbp]
	\centering
	\includegraphics[width=0.5\textwidth]{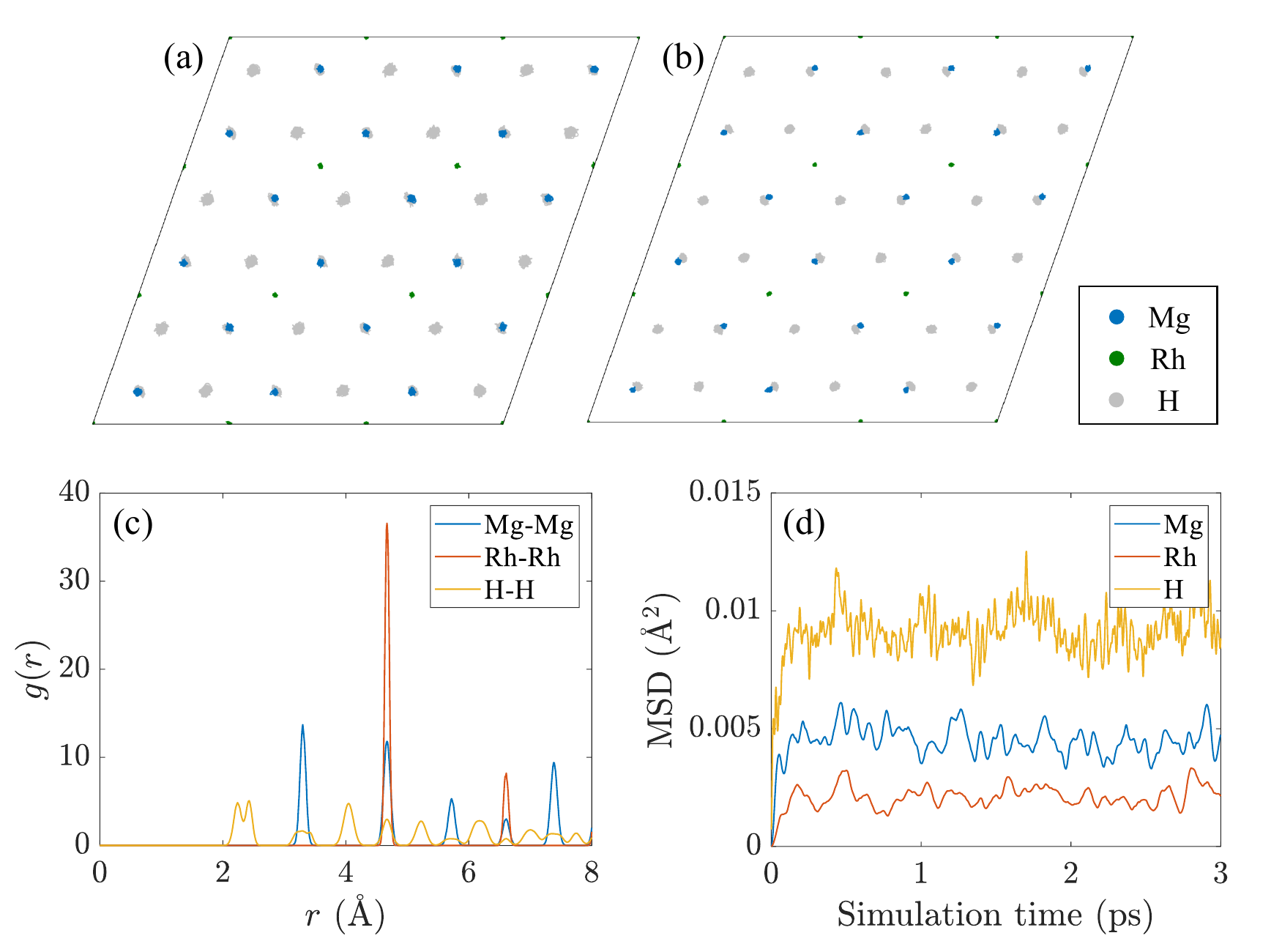}
	\caption{[100] view of trajectories of centroid mode of all magnesium (blue), rhodium (green), and hydrogen (gray) atoms in PIMD simulations for Mg$_2$RhH$_6$ at 50~K under (a) 0~GPa and (b) 30~GPa. (c) and (d) are the corresponding RDF and MSD at 0~GPa.}
	\label{fig:PIMD}
\end{figure}
The results of PIMD simulations are shown in Fig.~\ref{fig:PIMD}. Figures~\ref{fig:PIMD}(a) and \ref{fig:PIMD}(b) illustrate the trajectories of all ions in Mg$_2$RhH$_6$ at 0~GPa and 30~GPa. Its radial distribution function (RDF) and mean squared displacements (MSD) at 0~GPa are shown in Fig.~\ref{fig:PIMD}(c) and \ref{fig:PIMD}(d). It can be seen that all magnesium, rhodium and hydrogen ions vibrate near their equilibrium positions without diffusion, and their RDFs exhibit sharp peaks. Their MSD saturates quickly after brief equilibration, with the MSD of hydrogen ions reaching 9.2$\times10^{-3}$~\AA$^2$, 5.1$\times10^{-3}$~\AA$^2$, and 4.4$\times10^{-3}$~\AA$^2$ at 0~GPa, 30~GPa, and 50~GPa, respectively. These results indicate that Mg$_2$RhH$_6$ is a stable solid at the simulated temperature from 0 to 50~GPa.

However, previous experiment shows that Mg$_2$RhH$_6$ remains stable only above 30~GPa and dehydrogenates into Mg$_2$RhH$_5$ upon decompression below 30~GPa~\cite{Mg2RhH6}. Unfortunately, our PIMD simulations do not capture any signal of such decomposition at ambient pressure, which may be attributed to the constraint of the NVT ensemble. Constant $N$ and $V$ preclude volume relaxation and hydrogen release, thus restricting pathways for structural decomposition.

\subsection{SPIA results\label{sec:results}}
\begin{figure}[htbp]
	\centering
	\includegraphics[width=0.5\textwidth]{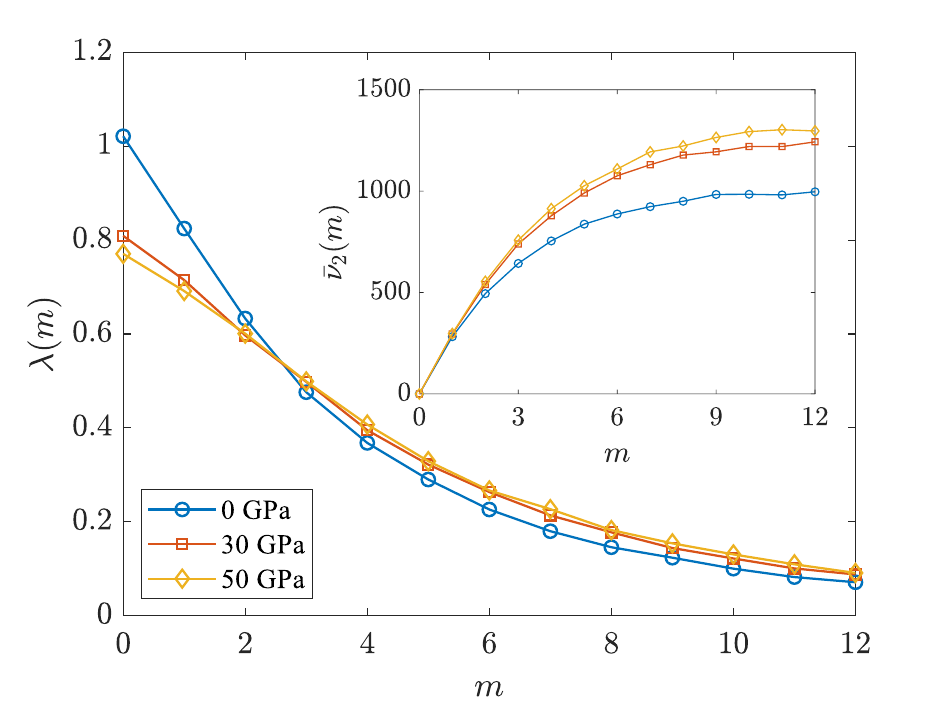}
	\caption{EPC parameters $\lambda(m)$ of Mg$_2$RhH$_6$ at 50~K under 0~GPa (blue line), 30~GPa (red line), and 50~GPa (yellow line). The inset shows the asymptotic behavior of $\bar{\nu}_2(m)=2\pi/\hbar\beta\sqrt{m^2\lambda(m)/\lambda(0)}$.}
	\label{fig:SPIA}
\end{figure}
Figure~\ref{fig:SPIA} shows the EPC parameters $\lambda(m)$ of Mg$_2$RhH$_6$ at 0~GPa, 30~GPa, and 50~GPa, as well as the behavior of $\bar{\nu}_2(m)=2\pi/\hbar\beta\sqrt{m^2\lambda(m)/\lambda(0)}$, whose asymptotic value gives the average phonon frequency $\bar{\nu}_2$. The detailed values of DOS, EPC parameters, average phonon frequencies, and $T_c$ in SPIA calculations are listed in Table~\ref{tab:SPIA}.
\begin{table}[tbp]
	\centering
	\begin{ruledtabular}
		\begin{tabular}{ccccc}
			Pressure & $N(\epsilon_F)$ (states/(eV~\AA$^3$)) & $\lambda(0)$ & $\bar{\nu}_2$ (K) & $T_c$ (K) \\
			\midrule
			0~GPa & 0.0229 & 1.02 & 1003 & 42.5 \\
			30~GPa & 0.0246 & 0.81 & 1294 & 36.4 \\
			50~GPa & 0.0254 & 0.77 & 1348 & 35.4 \\
		\end{tabular}
	\end{ruledtabular}
	\caption{SPIA results of Mg$_2$RhH$_6$ at 0~GPa, 30~GPa, and 50~GPa: the DOS at the Fermi level, the first EPC parameter $\lambda(0)$, average phonon frequency $\bar{\nu}_2$, and predicted $T_c$.}
	\label{tab:SPIA}
\end{table}

\begin{figure}[htbp]
	\centering
	\includegraphics[width=0.5\textwidth]{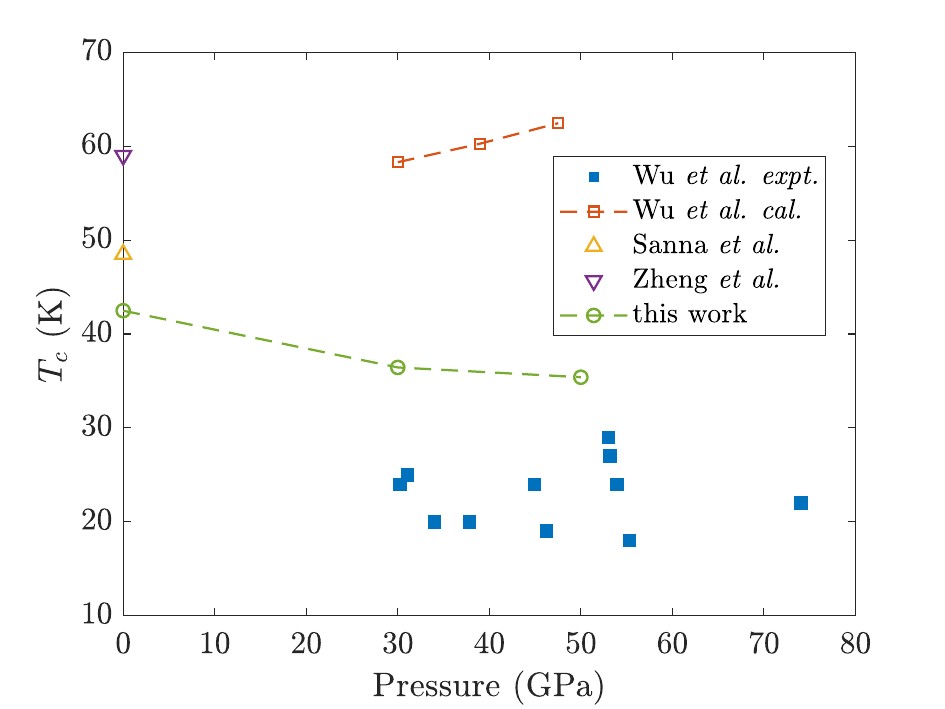}
	\caption{$T_c$ values of Mg$_2$RhH$_6$ at various pressures. Filled points indicate experimental data from Ref.~\cite{Mg2RhH6}. Empty points represent theoretical predictions from Refs.~\cite{X2MH6_1,X2MH6_2,ambient_search,Mg2RhH6} and our SPIA calculations.}
	\label{fig:Tc}
\end{figure}

Figure~\ref{fig:Tc} summarizes observed or predicted $T_c$ values of Mg$_2$RhH$_6$ from various experiments and calculations. It can be seen that our approach yields lower $T_c$ predictions than prior studies, in better agreement with experimental values.

Notably, we obtain a decreasing $T_c$-pressure relationship for Mg$_2$RhH$_6$ from 0 to 50~GPa. This can be explained by the competition between the growing electronic contribution and the weakening phononic contribution with increasing pressure in SM$_2$-TM-H$_6$ hydrides~\cite{X2MH6_el_ph}. As shown in Table~\ref{tab:SPIA}, pressure enhances the DOS per unit volume at the Fermi level, yet shifts the phonon frequencies away from the favorable regime ($\sim2\pi T_c$)~\cite{a2F_structure}. The overall effect leads to a monotonic decrease in $T_c$ with pressure. The experimentally observed irregular variations in $T_c$ with synthesis pressure, shown in Fig.~\ref{fig:Tc}, may be attributable to sample inhomogeneity and hydrogen deficiencies, as suggested in Ref.~\cite{Mg2RhH6}.

\subsection{Comparison with prior work\label{sec:comparison}}
\begin{figure}[htbp]
	\centering
	\includegraphics[width=0.5\textwidth]{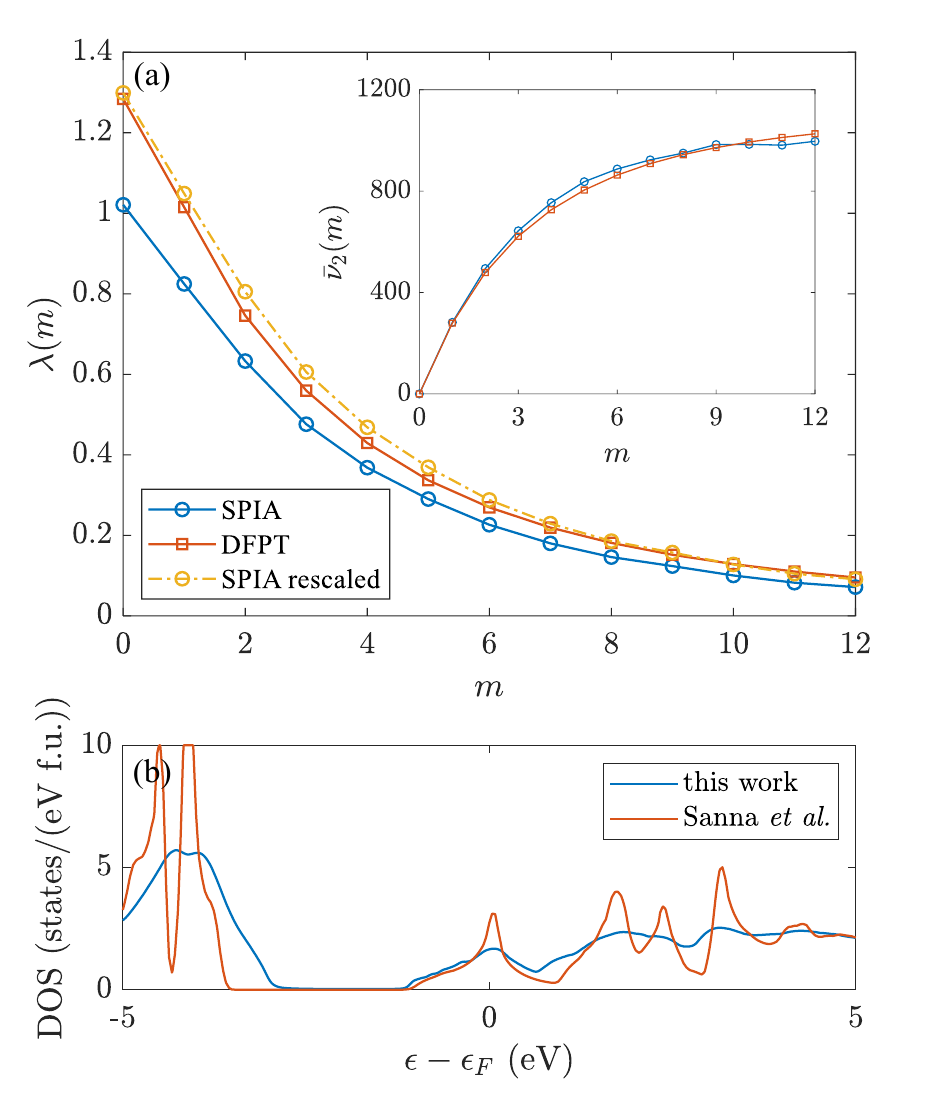}
	\caption{(a) EPC parameters $\lambda(m)$ of Mg$_2$RhH$_6$ at 50~K under 0~GPa calculated by SPIA (blue line), and DFPT using the Eliashberg spectral functions presented in Refs.~\cite{X2MH6_1,ambient_search} (red line). The inset shows the asymptotic behavior of $\bar{\nu}_2(m)$. The yellow dashed line denotes the EPC parameters of SPIA rescaled using the $N(\epsilon_F)$ from Refs.~\cite{X2MH6_1,ambient_search}. (b) The DOS of Mg$_2$RhH$_6$ at 0~GPa calculated using our method (see Sec.~\ref{sec:SPIA}, blue line) and conventional methods from Ref.~\cite{X2MH6_1} (red line).}
	\label{fig:comparison}
\end{figure}

The reduced EPC parameters and $T_c$ predictions compared with previous density functional perturbation theory (DFPT)~\cite{DFPT} calculations mainly results from the reduced DOS at the Fermi level instead of phonon anharmonicity. Figure~\ref{fig:comparison}(a) illustrates the EPC parameters $\lambda(m)$ and the behavior of $\bar{\nu}_2(m)$ of Mg$_2$RhH$_6$ at 0~GPa calculated by SPIA and DFPT~\cite{X2MH6_1,ambient_search}. Evidently, although the EPC parameters obtained via SPIA are substantially smaller than those from DFPT, the values of $\bar{\nu}_2(m)$ are quite close. This suggests that anharmonicity only weakly renormalizes the phonon spectrum, similar to the case of Mg$_2$IrH$_6$ in earlier stochastic self-consistent harmonic approximation (SSCHA) calculations~\cite{X2MH6_1,SSCHA}. However, upon rescaling our EPC parameters to the DOS from Ref.~\cite{X2MH6_1} ($N(\epsilon_F)=2.1$~states/(eV~f.u.) instead of 1.65~states/(eV~f.u.) in our calculations), the resulting EPC parameters become very close to those of the reference, indicating that the difference originates mainly from the DOS.

The reduction in $N(\epsilon_F)$ relative to conventional methods stems from the broadening of the DOS peak at the Fermi level, as shown in Fig.~\ref{fig:comparison}(b). The equilibrium configuration of Mg$_2$RhH$_6$ features a sharp DOS peak at the Fermi level~\cite{X2MH6_1}. Since our approach computes the DOS by averaging over PIMD sampling configurations, ionic fluctuations displace ions from their equilibrium positions and shift the DOS peak away from the Fermi level. This averaging broadens the Fermi-level DOS peak and thereby reduces $N(\epsilon_F)$.

Furthermore, the use of the Coulomb pseudopotential approximation may also exert a pronounced influence on $T_c$. For the Eliashberg spectral function of Mg$_2$RhH$_6$ in Ref.~\cite{X2MH6_1,ambient_search}, maintaining the full energy dependence of the Coulomb interaction yields a $T_c$ 10~K lower than that obtained using the Fermi-surface-averaged Coulomb pseudopotential $\mu^*$ (48.5~K vs 58.6~K). Therefore, a full treatment of the Coulomb interaction may further narrow the discrepancy between theoretical predictions and experiments.

\section{Summary\label{sec:summary}}
In conclusion, we apply SPIA to reinvestigate the EPC and superconductivity of Mg$_2$RhH$_6$, taking into account hydrogen quantum and anharmonic effects. While our PIMD simulations are unable to reproduce the ambient-pressure instability observed in experiments, we obtain reduced $T_c$ values closer to experimental results and a decreasing $T_c$-pressure relationship for Mg$_2$RhH$_6$. The reduced $T_c$ predictions primarily stem from the decreased DOS at the Fermi level due to the ionic fluctuations rather than phonon anharmonicity, and the $T_c$-pressure dependence is explained by the competing electronic and phononic contributions.

\begin{acknowledgments}
This work is supported by the National Natural Science Foundation of China under Grants No. 12574169 and No. 12174005, and the National Key R\&D Program of China under Grant No. 2021YFA1401900.
\end{acknowledgments}

\appendix
\section{Convergence of calculation\label{sec:convergence}}
\begin{figure}[htbp]
	\centering
	\includegraphics[width=0.5\textwidth]{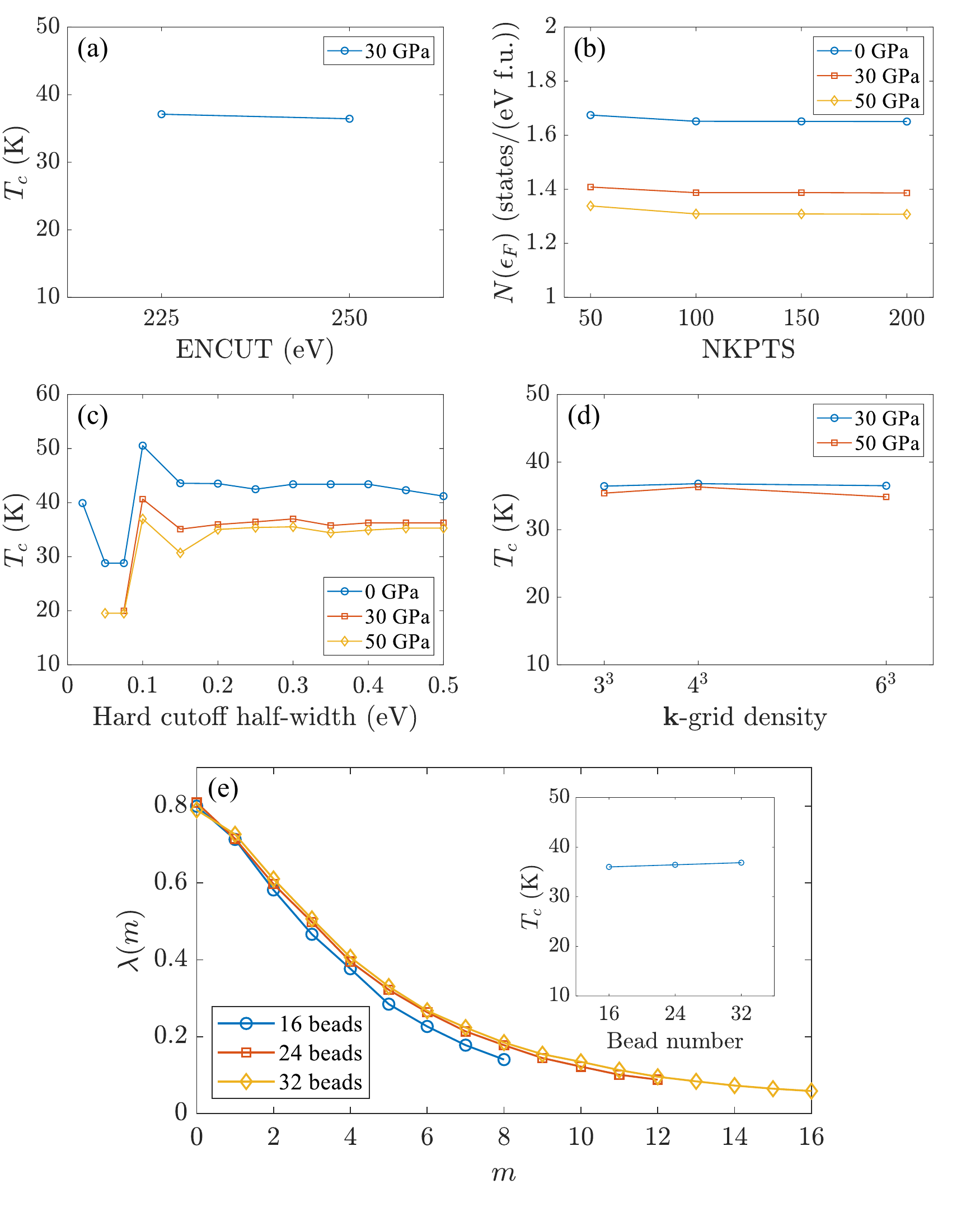}
	\caption{Convergence of SPIA calculations for Mg$_2$RhH$_6$. (a) $T_c$ values for different plane-wave energy cutoffs in DFT calculations. (b) $N(\epsilon_F)$ with respect to the number of supercell $\boldsymbol{k}$ points (NKPT) sampling (see Sec.~\ref{sec:SPIA}). (c) and (d) show $T_c$ values for varying cutoff half-widths and supercell $\boldsymbol{k}$-grid densities when averaging $\hat{W}$. (e) EPC parameters and $T_c$ values for different PIMD bead numbers in a $3\times3\times3$ supercell at 30~GPa.}
	\label{fig:convergence}
\end{figure}
In this section, we test the convergence of our SPIA calculations. First, as shown in Fig.~\ref{fig:convergence}(a), a plane-wave energy cutoff of 250~eV in DFT calculations is sufficient to obtain converged $T_c$ values. Next, the convergence of $N(\epsilon_F)$ and $\hat{W}$ average in Eq.~\eqref{eq:lambda} are shown in Figs.~\ref{fig:convergence}(b), \ref{fig:convergence}(c) and \ref{fig:convergence}(d). A sampling of 100 random supercell $\boldsymbol{k}$ points (i.e., supercell twisted boundary conditions) suffices to yield a converged DOS at the Fermi level. The $\hat{W}$ average exhibits a plateau for hard cutoff half-widths near 0.25~eV, comparable to the characteristic $\omega_{\mathrm{ph}}$ of Mg$_2$RhH$_6$. The $\hat{W}$ average is also insensitive to the supercell $\boldsymbol{k}$-grid density, with a $3\times3\times3$ $\boldsymbol{k}$-point grid being adequate.

Finally, we examine the convergence with respect to the bead number in our PIMD simulations. PIMD and SPIA calculations are carried out for Mg$_2$RhH$_6$ using 16, 24, and 32 beads in a $3\times3\times3$ supercell at 30~GPa. As shown in Fig.~\ref{fig:convergence}(e), the EPC parameters obtained with 24 and 32 beads agree well, with $T_c$ differing by less than 1~K. Thus, a bead number of 24 is sufficient for achieving convergence.

\section{Training of machine learning force field\label{sec:MLFF}}
We trained separate MLFFs for Mg$_2$RhH$_6$ at 0~GPa, 30~GPa, and 50~GPa. The training parameters are as follows. We use a $2\times2\times2$ supercell of Mg$_2$RhH$_6$ containing 72 atoms for all pressures. The (PI)MD simulations are performed in the NVT ensemble with a time step of 1~fs. A Langevin thermostat is used to control the temperature, and the Langevin friction coefficient is set to 10~ps$^{-1}$ for all atomic centroid modes. In DFT calculations, we use an energy cutoff of 500~eV for plane waves to expand electron wave functions and a $3\times3\times3$ $\Gamma$-centered $\boldsymbol{k}$-point grid to sample the Brillouin zone of the supercell. The radial and angular descriptors of MLFF are constructed using parameters ML\_SION=0.3, ML\_LMAX2=4, ML\_MRB=12, ML\_RCUT1=8 and ML\_RCUT2=5.

The training is performed in two steps. First, an on-the-fly MD training is performed. The temperature is raised from 20~K to 100~K in a 10-ps simulation. Second, quantum effects are taken into account by performing a PIMD simulation with bead number $N_b=8$. A 5-ps simulation is performed with the temperature raised from 50~K to 100~K. During the simulation, if the error of a structure exceeds a certain threshold, a DFT calculation is performed and the data is added to the training set.

The training results are as follows. For Mg$_2$RhH$_6$ at 0~GPa, 30~GPa, and 50~GPa, 1079, 909, 705 structures and (886, 634, 2686), (635, 518, 2223), (554, 451, 2270) local configurations for (Mg, Rh, H) are chosen, and the root-mean-square error (RMSE) of the force reaches 0.023~eV/\AA, 0.021~eV/\AA, 0.022~eV/\AA, respectively.

\bibliography{reference}

@PREAMBLE{
 "\providecommand{\noopsort}[1]{}" 
 # "\providecommand{\singleletter}[1]{#1}%" 
}

@article{hydride_Ashcroft,
	title = {Hydrogen Dominant Metallic Alloys: High Temperature Superconductors?},
	author = {Ashcroft, N. W.},
	journal = {Phys. Rev. Lett.},
	volume = {92},
	issue = {18},
	pages = {187002},
	numpages = {4},
	year = {2004},
	month = {May},
	publisher = {American Physical Society},
	doi = {10.1103/PhysRevLett.92.187002},
	url = {https://link.aps.org/doi/10.1103/PhysRevLett.92.187002}
}

@article{hydride_review,
	author = {Sun, Ying and Zhong, Xin and Liu, Hanyu and Ma, Yanming},
	title = {Clathrate metal superhydrides under high-pressure conditions: enroute to room-temperature superconductivity},
	journal = {National Science Review},
	volume = {11},
	number = {7},
	pages = {nwad270},
	year = {2024},
	month = {10},
	doi = {10.1093/nsr/nwad270},
	url = {https://doi.org/10.1093/nsr/nwad270},
}

@article{H3S_exp,
	title = {Conventional superconductivity at 203 kelvin at high pressures in the sulfur hydride system},
	volume = {525},
	issn = {0028-0836, 1476-4687},
	url = {https://www.nature.com/articles/nature14964},
	doi = {10.1038/nature14964},
	number = {7567},
	urldate = {2025-06-13},
	journal = {Nature},
	author = {Drozdov, A. P. and Eremets, M. I. and Troyan, I. A. and Ksenofontov, V. and Shylin, S. I.},
	month = sep,
	year = {2015},
	pages = {73--76},
}

@article{LaH10_exp1,
	title = {Superconductivity at 250 {K} in lanthanum hydride under high pressures},
	volume = {569},
	issn = {0028-0836, 1476-4687},
	url = {https://www.nature.com/articles/s41586-019-1201-8},
	doi = {10.1038/s41586-019-1201-8},
	number = {7757},
	urldate = {2025-06-13},
	journal = {Nature},
	author = {Drozdov, A. P. and Kong, P. P. and Minkov, V. S. and Besedin, S. P. and Kuzovnikov, M. A. and Mozaffari, S. and Balicas, L. and Balakirev, F. F. and Graf, D. E. and Prakapenka, V. B. and Greenberg, E. and Knyazev, D. A. and Tkacz, M. and Eremets, M. I.},
	month = may,
	year = {2019},
	pages = {528--531},
}

@article{LaH10_exp2,
	title = {Evidence for Superconductivity above 260 {K} in Lanthanum Superhydride at Megabar Pressures},
	author = {Somayazulu, Maddury and Ahart, Muhtar and Mishra, Ajay K. and Geballe, Zachary M. and Baldini, Maria and Meng, Yue and Struzhkin, Viktor V. and Hemley, Russell J.},
	journal = {Phys. Rev. Lett.},
	volume = {122},
	issue = {2},
	pages = {027001},
	numpages = {6},
	year = {2019},
	month = {Jan},
	publisher = {American Physical Society},
	doi = {10.1103/PhysRevLett.122.027001},
	url = {https://link.aps.org/doi/10.1103/PhysRevLett.122.027001}
}

@article{CaH6_exp1,
	title = {High-Temperature Superconducting Phase in Clathrate Calcium Hydride {CaH}$_6$ up to 215 {K} at a Pressure of 172 {GPa}},
	author = {Ma, Liang and Wang, Kui and Xie, Yu and Yang, Xin and Wang, Yingying and Zhou, Mi and Liu, Hanyu and Yu, Xiaohui and Zhao, Yongsheng and Wang, Hongbo and Liu, Guangtao and Ma, Yanming},
	journal = {Phys. Rev. Lett.},
	volume = {128},
	issue = {16},
	pages = {167001},
	numpages = {6},
	year = {2022},
	month = {Apr},
	publisher = {American Physical Society},
	doi = {10.1103/PhysRevLett.128.167001},
	url = {https://link.aps.org/doi/10.1103/PhysRevLett.128.167001}
}

@article{CaH6_exp2,
	title = {Superconductivity above 200 {K} discovered in superhydrides of calcium},
	volume = {13},
	issn = {2041-1723},
	url = {https://www.nature.com/articles/s41467-022-30454-w},
	doi = {10.1038/s41467-022-30454-w},
	number = {1},
	urldate = {2025-06-13},
	journal = {Nature Communications},
	author = {Li, Zhiwen and He, Xin and Zhang, Changling and Wang, Xiancheng and Zhang, Sijia and Jia, Yating and Feng, Shaomin and Lu, Ke and Zhao, Jianfa and Zhang, Jun and Min, Baosen and Long, Youwen and Yu, Richeng and Wang, Luhong and Ye, Meiyan and Zhang, Zhanshuo and Prakapenka, Vitali and Chariton, Stella and Ginsberg, Paul A. and Bass, Jay and Yuan, Shuhua and Liu, Haozhe and Jin, Changqing},
	month = may,
	year = {2022},
	pages = {2863},
}

@article{YH6_exp1,
	author = {Troyan, Ivan A. and Semenok, Dmitrii V. and Kvashnin, Alexander G. and Sadakov, Andrey V. and Sobolevskiy, Oleg A. and Pudalov, Vladimir M. and Ivanova, Anna G. and Prakapenka, Vitali B. and Greenberg, Eran and Gavriliuk, Alexander G. and Lyubutin, Igor S. and Struzhkin, Viktor V. and Bergara, Aitor and Errea, Ion and Bianco, Raffaello and Calandra, Matteo and Mauri, Francesco and Monacelli, Lorenzo and Akashi, Ryosuke and Oganov, Artem R.},
	title = {Anomalous High-Temperature Superconductivity in {YH}$_6$},
	journal = {Advanced Materials},
	volume = {33},
	number = {15},
	pages = {2006832},
	doi = {https://doi.org/10.1002/adma.202006832},
	url = {https://advanced.onlinelibrary.wiley.com/doi/abs/10.1002/adma.202006832},
	year = {2021}
}

@article{YH_exp2,
	title = {Superconductivity up to 243 {K} in the yttrium-hydrogen system under high pressure},
	volume = {12},
	issn = {2041-1723},
	url = {https://www.nature.com/articles/s41467-021-25372-2},
	doi = {10.1038/s41467-021-25372-2},
	number = {1},
	urldate = {2025-03-06},
	journal = {Nature Communications},
	author = {Kong, Panpan and Minkov, Vasily S. and Kuzovnikov, Mikhail A. and Drozdov, Alexander P. and Besedin, Stanislav P. and Mozaffari, Shirin and Balicas, Luis and Balakirev, Fedor Fedorovich and Prakapenka, Vitali B. and Chariton, Stella and Knyazev, Dmitry A. and Greenberg, Eran and Eremets, Mikhail I.},
	month = aug,
	year = {2021},
	pages = {5075},
}

@article{YH_exp3,
	doi = {10.1088/1674-1056/ac872e},
	url = {https://dx.doi.org/10.1088/1674-1056/ac872e},
	year = {2022},
	month = {sep},
	publisher = {Chinese Physical Society and IOP Publishing Ltd},
	volume = {31},
	number = {10},
	pages = {106201},
	author = {Wang, Yingying and Wang, Kui and Sun, Yao and Ma, Liang and Wang, Yanchao and Zou, Bo and Liu, Guangtao and Zhou, Mi and Wang, Hongbo},
	title = {Synthesis and superconductivity in yttrium superhydrides under high pressure},
	journal = {Chinese Physics B},
}

@misc{LaSc2H24,
	title={Room-Temperature Superconductivity at 298 {K} in Ternary {La}-{Sc}-{H} System at High-pressure Conditions}, 
	author={Yinggang Song and Chuanheng Ma and Hongbo Wang and Mi Zhou and Yanpeng Qi and Weizheng Cao and Shourui Li and Hanyu Liu and Guangtao Liu and Yanming Ma},
	year={2025},
	eprint={2510.01273},
	archivePrefix={arXiv},
	primaryClass={cond-mat.supr-con},
	url={https://arxiv.org/abs/2510.01273}, 
}

@article{Mg2IrH6,
	title = {Feasible Route to High-Temperature Ambient-Pressure Hydride Superconductivity},
	author = {Dolui, Kapildeb and Conway, Lewis J. and Heil, Christoph and Strobel, Timothy A. and Prasankumar, Rohit P. and Pickard, Chris J.},
	journal = {Phys. Rev. Lett.},
	volume = {132},
	issue = {16},
	pages = {166001},
	numpages = {7},
	year = {2024},
	month = {Apr},
	publisher = {American Physical Society},
	doi = {10.1103/PhysRevLett.132.166001},
	url = {https://link.aps.org/doi/10.1103/PhysRevLett.132.166001}
}

@article{X2MH6_1,
	title = {Prediction of ambient pressure conventional superconductivity above 80 {K} in hydride compounds},
	volume = {10},
	issn = {2057-3960},
	url = {https://www.nature.com/articles/s41524-024-01214-9},
	doi = {10.1038/s41524-024-01214-9},
	number = {1},
	urldate = {2025-06-19},
	journal = {npj Computational Materials},
	author = {Sanna, Antonio and Cerqueira, Tiago F. T. and Fang, Yue-Wen and Errea, Ion and Ludwig, Alfred and Marques, Miguel A. L.},
	month = feb,
	year = {2024},
	pages = {44},
}

@article{X2MH6_2,
	title = {Prediction of ambient pressure superconductivity in cubic ternary hydrides with {MH}$_6$ octahedra},
	journal = {Materials Today Physics},
	volume = {42},
	pages = {101374},
	year = {2024},
	issn = {2542-5293},
	doi = {https://doi.org/10.1016/j.mtphys.2024.101374},
	url = {https://www.sciencedirect.com/science/article/pii/S2542529324000506},
	author = {Feng Zheng and Zhen Zhang and Zepeng Wu and Shunqing Wu and Qiubao Lin and Renhai Wang and Yimei Fang and Cai-Zhuang Wang and Vladimir Antropov and Yang Sun and Kai-Ming Ho},
}

@article{ambient_search,
	author = {Cerqueira, Tiago F. T. and Fang, Yue-Wen and Errea, Ion and Sanna, Antonio and Marques, Miguel A. L.},
	title = {Searching Materials Space for Hydride Superconductors at Ambient Pressure},
	journal = {Advanced Functional Materials},
	volume = {34},
	number = {40},
	pages = {2404043},
	doi = {https://doi.org/10.1002/adfm.202404043},
	url = {https://advanced.onlinelibrary.wiley.com/doi/abs/10.1002/adfm.202404043},
	year = {2024}
}

@article{ambient_search_2,
	title = {Machine learning driven exploration of hydride superconductors at ambient pressure},
	journal = {Computational Materials Today},
	volume = {10},
	pages = {100052},
	year = {2026},
	issn = {2950-4635},
	doi = {https://doi.org/10.1016/j.commt.2026.100052},
	url = {https://www.sciencedirect.com/science/article/pii/S2950463526000074},
	author = {Paulo R. Pires and Thalis H.B. {da Silva} and Kun Gao and Kaja H. Hiorth and Tiago F.T. Cerqueira and Théo Cavignac and Pierre-Paul {De Breuck} and Hai-Chen Wang and Đorđe Dangić and Yue-Wen Fang and Antonio Sanna and Wenwen Cui and Ion Errea and Päivi Törmä and Miguel A.L. Marques},
}

@article{ambient_maximum,
	title = {The maximum {$T_c$} of conventional superconductors at ambient pressure},
	volume = {16},
	issn = {2041-1723},
	url = {https://www.nature.com/articles/s41467-025-63702-w},
	doi = {10.1038/s41467-025-63702-w},
	number = {1},
	urldate = {2025-09-22},
	journal = {Nature Communications},
	author = {Gao, Kun and Cerqueira, Tiago F. T. and Sanna, Antonio and Fang, Yue-Wen and Dangić, Đorđe and Errea, Ion and Wang, Hai-Chen and Botti, Silvana and Marques, Miguel A. L.},
	month = sep,
	year = {2025},
	pages = {8253},
}

@article{ambient_thermodynamic,
	title = {Search for thermodynamically stable ambient-pressure superconducting hydrides in the {GNoME} database},
	volume = {9},
	issn = {2399-3650},
	url = {https://www.nature.com/articles/s42005-026-02552-4},
	doi = {10.1038/s42005-026-02552-4},
	number = {1},
	urldate = {2026-04-17},
	journal = {Communications Physics},
	author = {Sanna, Antonio and Cerqueira, Tiago F. T. and Cubuk, Ekin Dogus and Errea, Ion and Fang, Yue-Wen},
	month = feb,
	year = {2026},
	pages = {94},
}

@article{Mg2RhH6,
	author = {Wu, Linjing and Wang, Zelong and Liu, Guiqi and Zhang, Jun and Ge, Yanfeng and Su, Yuanhao and Chen, Runteng and Liu, Hongyu and Li, Wenmin and Zhang, Sijia and Zhu, Jingcheng and Zhao, Jianfa and Deng, Zheng and Feng, Shaomin and Song, Jing and Liu, Qingqing and Li, Xiang and Liu, Haozhe and Kong, Panpan and Wang, Xiancheng and Jin, Changqing},
	title = {Superconducting
	Hydride {Mg}$_2${RhH}$_6$ Experimentally Achieved at Lower
	Pressure},
	journal = {Journal of the American Chemical Society},
	volume = {148},
	number = {34},
	pages = {36854-36862},
	year = {2026},
	month = {09},
	issn = {0002-7863},
	doi = {10.1021/jacs.6c08889},
	url = {https://doi.org/10.1021/jacs.6c08889},
}

@article{H3S_SSCHA,
	title = {High-Pressure Hydrogen Sulfide from First Principles: A Strongly Anharmonic Phonon-Mediated Superconductor},
	author = {Errea, Ion and Calandra, Matteo and Pickard, Chris J. and Nelson, Joseph and Needs, Richard J. and Li, Yinwei and Liu, Hanyu and Zhang, Yunwei and Ma, Yanming and Mauri, Francesco},
	journal = {Phys. Rev. Lett.},
	volume = {114},
	issue = {15},
	pages = {157004},
	numpages = {5},
	year = {2015},
	month = {Apr},
	publisher = {American Physical Society},
	doi = {10.1103/PhysRevLett.114.157004},
	url = {https://link.aps.org/doi/10.1103/PhysRevLett.114.157004}
}

@article{CaH6_SSCHA,
	title = {Quantum and Anharmonic Effects in Superconducting ${I}m\bar{3}m$ {CaH}$_6$ Under High Pressure: A First-Principles Study},
	volume = {127},
	issn = {1932-7447},
	url = {https://doi.org/10.1021/acs.jpcc.3c06664},
	doi = {10.1021/acs.jpcc.3c06664},
	number = {49},
	journal = {The Journal of Physical Chemistry C},
	author = {Hou, Pugeng and Huo, Zihao and Duan, Defang},
	month = dec,
	year = {2023},
	pages = {23980--23987},
}

@article{YH_SPIA,
	title = {Anharmonicity and {Coulomb} pseudopotential effects on superconductivity in {${\mathrm{YH}}_{6}$} and {${\mathrm{YH}}_{9}$}},
	author = {Ding, Yucheng and Chen, Haoran and Shi, Junren},
	journal = {Phys. Rev. B},
	volume = {112},
	issue = {18},
	pages = {184517},
	numpages = {7},
	year = {2025},
	month = {Nov},
	publisher = {American Physical Society},
	doi = {10.1103/8y74-91v2},
	url = {https://link.aps.org/doi/10.1103/8y74-91v2}
}

@article{Li2AuH6_SPIA,
	title = {Kinetic instability and superconductivity in {${\mathrm{Li}}_{2}{\mathrm{AuH}}_{6}$} and {${\mathrm{Li}}_{2}{\mathrm{AgH}}_{6}$} at ambient pressure},
	author = {Ding, Yucheng and Chen, Haoran and Shi, Junren},
	journal = {Phys. Rev. B},
	volume = {114},
	issue = {1},
	pages = {014508},
	numpages = {7},
	year = {2026},
	month = {Jul},
	publisher = {American Physical Society},
	doi = {10.1103/w7rx-sknt},
	url = {https://link.aps.org/doi/10.1103/w7rx-sknt}
}

@article{SSCHA,
	title = {The stochastic self-consistent harmonic approximation: calculating vibrational properties of materials with full quantum and anharmonic effects},
	volume = {33},
	issn = {0953-8984, 1361-648X},
	url = {https://iopscience.iop.org/article/10.1088/1361-648X/ac066b},
	doi = {10.1088/1361-648X/ac066b},
	number = {36},
	urldate = {2025-09-29},
	journal = {Journal of Physics: Condensed Matter},
	author = {Monacelli, Lorenzo and Bianco, Raffaello and Cherubini, Marco and Calandra, Matteo and Errea, Ion and Mauri, Francesco},
	month = sep,
	year = {2021},
	pages = {363001},
}

@article{PIMD,
	author = {Chandler, David and Wolynes, Peter G.},
	title = {Exploiting the isomorphism between quantum theory and classical statistical mechanics of polyatomic fluids},
	journal = {The Journal of Chemical Physics},
	volume = {74},
	number = {7},
	pages = {4078-4095},
	year = {1981},
	month = {04},
	issn = {0021-9606},
	doi = {10.1063/1.441588},
	url = {https://doi.org/10.1063/1.441588},
}

@article{AI_PIMD,
	author = {Marx, Dominik and Parrinello, Michele},
	title = {\textit{Ab initio} path integral molecular dynamics: Basic ideas},
	journal = {The Journal of Chemical Physics},
	volume = {104},
	number = {11},
	pages = {4077-4082},
	year = {1996},
	month = {03},
	issn = {0021-9606},
	doi = {10.1063/1.471221},
	url = {https://doi.org/10.1063/1.471221},
}

@article{SPIA,
	title = {Superconducting transition temperatures of metallic liquids},
	author = {Liu, Huiying and Yuan, Ying and Liu, Donghao and Li, Xin-Zheng and Shi, Junren},
	journal = {Phys. Rev. Res.},
	volume = {2},
	issue = {1},
	pages = {013340},
	numpages = {14},
	year = {2020},
	month = {Mar},
	publisher = {American Physical Society},
	doi = {10.1103/PhysRevResearch.2.013340},
	url = {https://link.aps.org/doi/10.1103/PhysRevResearch.2.013340}
}

@article{H_SPIA,
	title = {First-principles estimation of the superconducting transition temperature of a metallic hydrogen liquid},
	author = {Chen, Haoran and Zhang, Xiao-Wei and Li, Xin-Zheng and Shi, Junren},
	journal = {Phys. Rev. B},
	volume = {104},
	issue = {18},
	pages = {184516},
	numpages = {8},
	year = {2021},
	month = {Nov},
	publisher = {American Physical Society},
	doi = {10.1103/PhysRevB.104.184516},
	url = {https://link.aps.org/doi/10.1103/PhysRevB.104.184516}
}

@article{H3S_SPIA,
	title = {Stochastic path-integral approach for predicting the superconducting temperatures of anharmonic solids},
	author = {Chen, Haoran and Shi, Junren},
	journal = {Phys. Rev. B},
	volume = {106},
	issue = {18},
	pages = {184501},
	numpages = {11},
	year = {2022},
	month = {Nov},
	publisher = {American Physical Society},
	doi = {10.1103/PhysRevB.106.184501},
	url = {https://link.aps.org/doi/10.1103/PhysRevB.106.184501}
}

@article{VASP,
	title = {Efficient iterative schemes for \textit{ab initio} total-energy calculations using a plane-wave basis set},
	author = {Kresse, G. and Furthm\"uller, J.},
	journal = {Phys. Rev. B},
	volume = {54},
	issue = {16},
	pages = {11169--11186},
	numpages = {0},
	year = {1996},
	month = {Oct},
	publisher = {American Physical Society},
	doi = {10.1103/PhysRevB.54.11169},
	url = {https://link.aps.org/doi/10.1103/PhysRevB.54.11169}
}

@article{PAW,
	title = {From ultrasoft pseudopotentials to the projector augmented-wave method},
	author = {Kresse, G. and Joubert, D.},
	journal = {Phys. Rev. B},
	volume = {59},
	issue = {3},
	pages = {1758--1775},
	numpages = {0},
	year = {1999},
	month = {Jan},
	publisher = {American Physical Society},
	doi = {10.1103/PhysRevB.59.1758},
	url = {https://link.aps.org/doi/10.1103/PhysRevB.59.1758}
}

@article{PBE,
	title = {Generalized Gradient Approximation Made Simple},
	author = {Perdew, John P. and Burke, Kieron and Ernzerhof, Matthias},
	journal = {Phys. Rev. Lett.},
	volume = {77},
	issue = {18},
	pages = {3865--3868},
	numpages = {0},
	year = {1996},
	month = {Oct},
	publisher = {American Physical Society},
	doi = {10.1103/PhysRevLett.77.3865},
	url = {https://link.aps.org/doi/10.1103/PhysRevLett.77.3865}
}

@article{Langevin,
	author = {Ceriotti, Michele and Parrinello, Michele and Markland, Thomas E. and Manolopoulos, David E.},
	title = {Efficient stochastic thermostatting of path integral molecular dynamics},
	journal = {The Journal of Chemical Physics},
	volume = {133},
	number = {12},
	pages = {124104},
	year = {2010},
	month = {09},
	issn = {0021-9606},
	doi = {10.1063/1.3489925},
	url = {https://doi.org/10.1063/1.3489925},
}

@article{LMH_SPIA,
	title = {Coexistence of superconductivity and superionicity in {Li}$_2${Mg}{H}$_{16}$},
	author = {Chen, Haoran and Shi, Junren},
	journal = {Phys. Rev. B},
	volume = {109},
	issue = {14},
	pages = {L140505},
	numpages = {5},
	year = {2024},
	month = {Apr},
	publisher = {American Physical Society},
	doi = {10.1103/PhysRevB.109.L140505},
	url = {https://link.aps.org/doi/10.1103/PhysRevB.109.L140505}
}

@article{Allen-Dynes,
	title = {Transition temperature of strong-coupled superconductors reanalyzed},
	author = {Allen, P. B. and Dynes, R. C.},
	journal = {Phys. Rev. B},
	volume = {12},
	issue = {3},
	pages = {905--922},
	numpages = {0},
	year = {1975},
	month = {Aug},
	publisher = {American Physical Society},
	doi = {10.1103/PhysRevB.12.905},
	url = {https://link.aps.org/doi/10.1103/PhysRevB.12.905}
}

@misc{SPIA_program,
	author = {Haoran Chen},
	howpublished = {\url{https://github.com/Haoran-Chen-1115/SPIA}},
}

@article{mustar,
	title = {Calculation of the Superconducting State Parameters with Retarded Electron-Phonon Interaction},
	author = {Morel, P. and Anderson, P. W.},
	journal = {Phys. Rev.},
	volume = {125},
	issue = {4},
	pages = {1263--1271},
	numpages = {0},
	year = {1962},
	month = {Feb},
	publisher = {American Physical Society},
	doi = {10.1103/PhysRev.125.1263},
	url = {https://link.aps.org/doi/10.1103/PhysRev.125.1263}
}

@article{MLFF_1,
	title = {On-the-fly machine learning force field generation: Application to melting points},
	author = {Jinnouchi, Ryosuke and Karsai, Ferenc and Kresse, Georg},
	journal = {Phys. Rev. B},
	volume = {100},
	issue = {1},
	pages = {014105},
	numpages = {15},
	year = {2019},
	month = {Jul},
	publisher = {American Physical Society},
	doi = {10.1103/PhysRevB.100.014105},
	url = {https://link.aps.org/doi/10.1103/PhysRevB.100.014105}
}

@article{MLFF_2,
	title = {Phase Transitions of Hybrid Perovskites Simulated by Machine-Learning Force Fields Trained on the Fly with Bayesian Inference},
	author = {Jinnouchi, Ryosuke and Lahnsteiner, Jonathan and Karsai, Ferenc and Kresse, Georg and Bokdam, Menno},
	journal = {Phys. Rev. Lett.},
	volume = {122},
	issue = {22},
	pages = {225701},
	numpages = {5},
	year = {2019},
	month = {Jun},
	publisher = {American Physical Society},
	doi = {10.1103/PhysRevLett.122.225701},
	url = {https://link.aps.org/doi/10.1103/PhysRevLett.122.225701}
}

@article{MLFF_3,
	author = {Jinnouchi, Ryosuke and Karsai, Ferenc and Verdi, Carla and Asahi, Ryoji and Kresse, Georg},
	title = {Descriptors representing two- and three-body atomic distributions and their effects on the accuracy of machine-learned inter-atomic potentials},
	journal = {The Journal of Chemical Physics},
	volume = {152},
	number = {23},
	pages = {234102},
	year = {2020},
	month = {06},
	issn = {0021-9606},
	doi = {10.1063/5.0009491},
	url = {https://doi.org/10.1063/5.0009491},
}

@article{X2MH6_el_ph,
	title = {Disentangling electronic and phononic contributions to high-temperature superconductivity in {X}$_2${MH}$_6$ hydrides},
	journal = {Materials Today Physics},
	volume = {63},
	pages = {102089},
	year = {2026},
	issn = {2542-5293},
	doi = {https://doi.org/10.1016/j.mtphys.2026.102089},
	url = {https://www.sciencedirect.com/science/article/pii/S2542529326000805},
	author = {Feng Zheng and Shiya Chen and Zhen Zhang and Renhai Wang and Feng Zhang and Zi-zhong Zhu and Cai-Zhuang Wang and Vladimir Antropov and Yang Sun and Kai-Ming Ho},
}

@article{a2F_structure,
	title={The sensitivity of the transition temperature to changes in $\alpha^2{F}(\omega)$},
	author={Bergmann, G. and Rainer, D.},
	journal={Zeitschrift f{\"u}r Physik},
	volume={263},
	number={1},
	pages={59--68},
	year={1973},
	publisher={Springer},
	doi={10.1007/BF02351862}
}

@article{DFPT,
	title = {Electron-phonon interactions from first principles},
	author = {Giustino, Feliciano},
	journal = {Rev. Mod. Phys.},
	volume = {89},
	issue = {1},
	pages = {015003},
	numpages = {63},
	year = {2017},
	month = {Feb},
	publisher = {American Physical Society},
	doi = {10.1103/RevModPhys.89.015003},
	url = {https://link.aps.org/doi/10.1103/RevModPhys.89.015003}
}

\end{document}